\documentclass[lettersize,journal]{IEEEtran}
\usepackage{hyphenat}
\usepackage{amsmath,amsfonts}
\usepackage{algorithmic}
\usepackage{algorithm}
\usepackage{array}
\usepackage[caption=false,font=normalsize,labelfont=sf,textfont=sf]{subfig}
\usepackage{textcomp}
\usepackage{stfloats}
\usepackage{caption}
\usepackage{subcaption}
\usepackage{url}
\usepackage{verbatim}
\usepackage{booktabs}
\usepackage{mathrsfs}
\usepackage{graphicx}
\usepackage{multirow}
\usepackage{cite}
\usepackage{xcolor}

\usepackage[left=1.62cm,right=1.62cm,top=0.75in, bottom=1.04in]{geometry}

\begin{document}
\pagestyle{empty}

\title{RoSC: Robust Semantic Communication for Cross-Modal Retrieval}

\author{
  Yiming Du,
  Jian Li,
  Ziyu Wang,
  Mustafa Ibrahim,
  Rui Ning,
  Daniel Takabi\textsuperscript{†},
  Shuai Hao,
  and Lusi Li \\
  Department of Computer Science, Old Dominion University, Norfolk, VA, USA \\
  \textsuperscript{†} School of Cybersecurity, Old Dominion University, Norfolk, VA, USA\\
  \{ydu002, jli038, zwang007, mibra004, rning, takabi, shao, l3li\}@odu.edu
}

\maketitle
\thispagestyle{empty}

\begin{abstract}
Cross-modal retrieval over distorted wireless channels remains a key challenge in semantic communication (SemCom) systems. Although models such as CLIP achieve strong retrieval performance under clean conditions, their performance degrades substantially when channel noise disrupts cross-modal similarity relationships, particularly in low-SNR regimes.
To address this issue, we propose Robust Semantic Communication (RoSC), a framework that improves the noise resilience of cross-modal retrieval without modifying pretrained encoders.
 Specifically, RoSC employs a lightweight shared residual adapter to refine semantic features before transmission, improving their adaptability to channel distortion while preserving cross-modal alignment. We further introduce a batch-level SNR-aware noise injection strategy during training, enabling the model to generalize across a wide range of SNR conditions without SNR-specific fine-tuning. RoSC is backbone-agnostic and can be readily integrated with different CLIP variants while keeping their pretrained encoders frozen. Extensive experiments show that RoSC learns robust and discriminative representations, consistently improving both image-to-text (I2T) and text-to-image (T2I) retrieval performance across diverse SNR conditions.

\end{abstract}

\begin{IEEEkeywords}
Semantic consistency, cross-modal retrieval,  channel-aware transmission, and denoising
\end{IEEEkeywords}

\section{Introduction}

\IEEEPARstart{T}{raditional} communication systems are primarily designed to ensure reliable bit-level transmission, without explicitly considering the semantic meaning of the conveyed information. Guided by Shannon's information theory, this paradigm optimizes data rate, reliability, and spectral efficiency within channel capacity limits \cite{zhao2024heterogeneous, peng2025security}. However, emerging applications such as extended reality, autonomous driving, and the metaverse increasingly involve high-dimensional and semantically rich data \cite{liu2025multi}. In these scenarios, exact signal reconstruction may be inefficient when the ultimate goal is downstream understanding rather than bit-level recovery.

Semantic communication (SemCom) offers a different perspective by transmitting task-relevant semantic information instead of pursuing exact signal reconstruction \cite{wijesinghe2025taco, wang2025ecsc}. By prioritizing information that contributes directly to downstream tasks, SemCom can improve communication efficiency under limited bandwidth and noisy channel conditions. Existing studies have investigated semantic transmission for text~\cite{xie2021deep}, images~\cite{bourtsoulatze2019deep,xu2021wireless, wang2025contrastive}, and speech~\cite{weng2021semantic}. Channel-adaptive designs have also been developed to improve robustness across varying channel conditions~\cite{ding2021snr}. Nevertheless, these methods mainly focus on a single modality and optimize reconstruction quality or task-specific performance.

Recent advances in multimodal representation learning provide new opportunities for SemCom. CLIP~\cite{radford2021learning} maps images and texts into a shared embedding space, allowing their semantic relationships to be measured directly. This representation has been adopted in cross-modal retrieval methods~\cite{li2024ckdh} and provides a useful foundation for feature-level transmission. Meanwhile, task-oriented SemCom systems have explored image retrieval and visual question answering by jointly processing image and text information~\cite{xie2022task,xie2022vqa}. More recently, vision--language models have been introduced into cross-modal SemCom to extract and transmit compact textual semantics from images~\cite{jiang2025visual}. Generative SemCom methods have also used multimodal semantic features to guide image reconstruction at the receiver~\cite{liang2025image}. These studies demonstrate the potential of combining multimodal representations with semantic transmission.

Despite this progress, most existing SemCom approaches are designed for reconstruction, generation, or specific inference tasks, while the preservation of cross-modal similarity relationships under channel distortion remains insufficiently studied. Cross-modal retrieval depends on the relative similarities between a query and multiple candidates in a shared embedding space~\cite{wang2025cross}. Consequently, even small feature perturbations may alter candidate rankings and cause an incorrect item to become more similar to the query than its matched counterpart. This property makes cross-modal retrieval particularly sensitive to channel noise. Therefore, a retrieval-oriented SemCom system should preserve not only individual semantic features but also the relative similarity structure among cross-modal candidates.

To address this challenge, we propose Robust Semantic Communication (RoSC), a framework for cross-modal retrieval over noisy wireless channels. RoSC keeps the pretrained semantic encoders frozen and introduces a lightweight shared residual adapter to refine image and text features before transmission. The shared adapter applies a consistent transformation to both modalities, helping preserve their alignment in the pretrained embedding space. Inspired by SNR-adaptive JSCC~\cite{ding2021snr}, we further employ a batch-level SNR-aware noise injection strategy that exposes the model to different channel conditions during training, avoiding SNR-specific fine-tuning. Finally, RoSC combines contrastive alignment with similarity distribution distillation to preserve the relative similarity structure under channel distortion. Our main contributions are summarized as follows:
\begin{itemize}
    \item We propose a unified SemCom framework for image-to-text and text-to-image retrieval, enabling the transmission and comparison of image and text representations within a shared semantic space.

    \item We introduce a lightweight shared residual adapter and a similarity-preserving training objective to improve retrieval robustness while keeping the pretrained encoders frozen.

    \item We develop a batch-level SNR-aware training strategy that supports a wide range of SNR conditions and demonstrate that RoSC can be applied to different CLIP backbones without architecture-specific modifications.
\end{itemize}

\vspace{-0.3cm}
\section{System Model}
In this paper, we consider a SemCom system for cross-modal retrieval tasks, including image-to-text (I2T) and text-to-image (T2I) retrieval. Both the transmitter and receiver are equipped with an image encoder and a text encoder without the need for separate decoders. This enables the extraction of modality-specific semantic representations and facilitates cross-modal retrieval.
Let $(x_i, t_i)$ denote an image-text pair, where $x_i \in \mathbb{R}^{H \times W \times 3}$ represents an image, and $t_i$ contains its associated textual captions. 

(1) In the I2T retrieval task, the transmitter has access only to images, while the receiver only has access to the candidate captions. At the transmitter, the image encoder is employed to map the input image to a semantic embedding:
\begin{equation}
\mathbf{v}_i = f_{\text{img}}(x_i), \quad 
\mathbf{v}_i \in \mathbb{R}^d
\end{equation}
The bandwidth compression ratio is defined as BCR = $d/M$, where $M=H \times W \times 3$ denotes the source bandwidth. Then, the embedding $\mathbf{v}_i$ is transmitted over a noisy wireless channel. Considering a Rayleigh fading additive Gaussian noise channel, the received embedding is given by
\begin{equation}\label{eq:Rayleigh}
\hat{\mathbf{v}}_i = \mathbf{h} \odot \mathbf{v}_i + \mathbf{n},
\end{equation}
where $\mathbf{n} \sim \mathcal{N}(0, \sigma^2 \mathbf{I})$ denotes independent and identically distributed (i.i.d.) Gaussian noise with variance $\sigma^2$; and $\mathbf{h} \in \mathbb{R}^d$ denotes the channel fading coefficients with Rayleigh-distributed magnitudes; and $\odot$ denotes element-wise multiplication. The additive white Gaussian noise (AWGN) channel is a special case with $\mathbf{h}=\textbf{1}$.
These channel effects can disrupt the geometric structure of the semantic embedding space.

At the receiver,  to perform I2T retrieval, the receiver encodes candidate captions into semantic embeddings:
\begin{equation}
\mathbf{u}_j = f_{\text{txt}}(t_j), \quad 
\mathbf{u}_j \in \mathbb{R}^d.
\end{equation}

The I2T retrieval result is obtained by computing the cosine similarity between the received (noisy) image embedding and each text embedding:
\begin{equation}
\text{sim}_{\rm{I2T}}(i,j) = \cos(\hat{\mathbf{v}}_i, \mathbf{u}_j).
\end{equation}
Captions are ranked based on $\text{sim}_{\rm{I2T}}(i,j)$ for the received image embedding $\hat{\mathbf{v}}_i$, and the top matches are returned.

(2) The T2I setting is symmetric. The transmitter has access only to captions, while the receiver only has access to the candidate images. The transmitter encodes text into embeddings: 
\(
\mathbf{u}_i = f_{\text{txt}}(\mathcal{T}_i)
\). They are then transmitted over the same channel models:
\begin{equation}\label{eq:AWGN2}
\hat{\mathbf{u}}_i = \mathbf{u}_i + \mathbf{n}, \; \rm{or} \;\,
\hat{\mathbf{u}}_i = \mathbf{h} \odot \mathbf{u}_i + \mathbf{n}. 
\end{equation}
At the receiver, images are encoded as: 
\(
\mathbf{v}_j = f_{\text{img}}(\mathcal{I}_j), 
\)
and retrieval is performed via:
\(
\text{sim}_{\rm{T2I}}(i,j) = \cos(\hat{\mathbf{u}}_i, \mathbf{v}_j).
\)

\section{Methodology}
\label{sec:method}

We propose the RoSC framework for cross-modal retrieval under wireless channel distortion. As illustrated in Fig. 1, the proposed method consists of four key modules: 
(1) semantic feature extraction, 
(2) robust feature adaptation, 
(3) SNR-aware injection, and 
(4) cross-modal alignment with contrastive learning and similarity distribution distillation. 
The entire framework is trained end-to-end with only the adapter parameters updated, while the pretrained encoders remain fixed. This design enables a unified model that generalizes across both I2T and T2I retrieval tasks without requiring SNR-specific tuning.

\begin{figure*}[htbp]
    \centering
    \includegraphics[width=\textwidth]{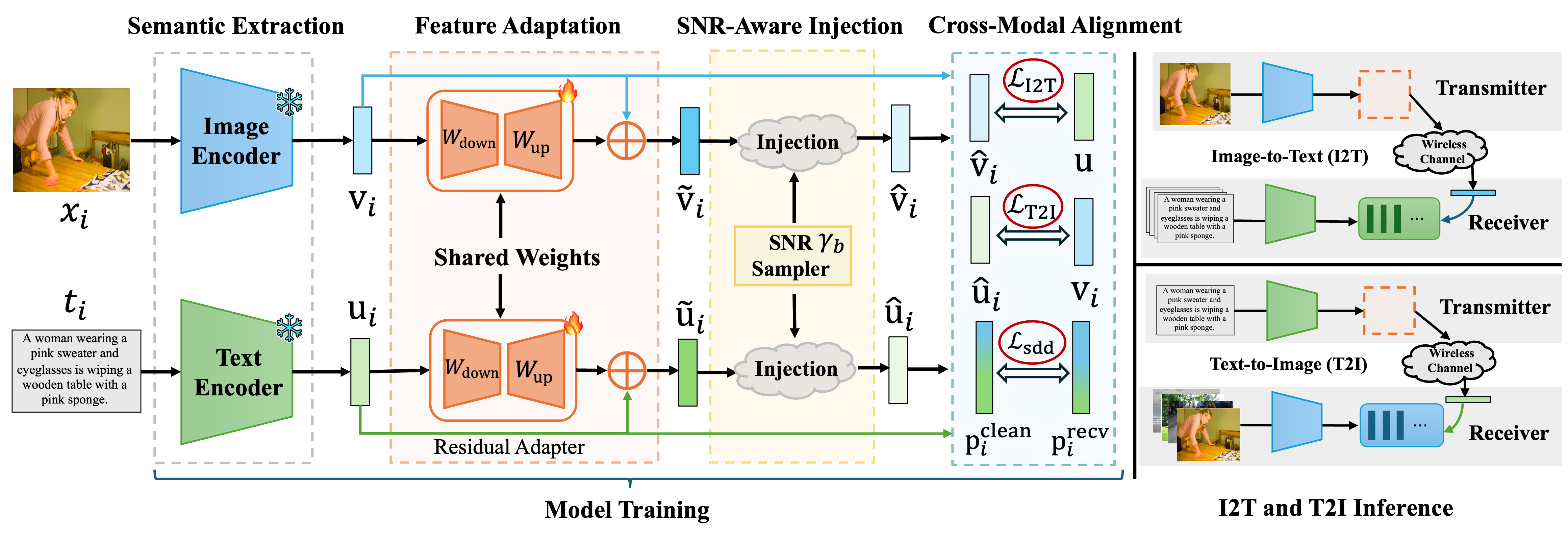}
    \caption{Overview of RoSC. Image and text features are extracted using frozen pretrained encoders and refined via a shared residual adapter. During training, SNR-aware noise is injected to simulate channel distortion, and the model is optimized with contrastive alignment (I2T/T2I) and similarity distribution distillation to preserve cross-modal structure. In inference, features are processed via the adapter and evaluated under different channel conditions, enabling robust cross-modal retrieval.}
    \label{fig:RoSC}
    \vspace{-0.2mm}
\end{figure*}


\subsection{Semantic Feature Extraction}
Let $\mathcal{D} = \{(x_i, t_i)\}_{i=1}^N$ denote a cross-modal dataset consisting of $N$ image--text pairs. We adopt a pretrained CLIP model as the backbone for semantic encoding, where both the image encoder $f_{\text{img}}(\cdot)$ and the text encoder $f_{\text{txt}}(\cdot)$ are kept frozen to preserve their strong generalization ability. For each pair, the image $x_i$ and its corresponding text caption $t_i$ are mapped into a shared embedding space as:
\begin{equation}
\mathbf{v}_i = f_{\text{img}}(x_i), \quad \mathbf{u}_i = f_{\text{txt}}(t_i),
\end{equation}
where $\mathbf{v}_i, \mathbf{u}_i \in \mathbb{R}^d$ denote the image and text embeddings, respectively.

\subsection{Robust Feature Adaptation}

Semantic embeddings produced by pretrained models are learned under clean conditions and can be sensitive to channel perturbations. We therefore introduce a lightweight shared residual adapter to refine the image and text embeddings before transmission. Although the two modalities may follow different distributions, CLIP maps them into a shared semantic space. Applying the same adapter to both modalities encourages consistent feature refinement and helps reduce the modality-specific drift that may arise from using separate transformations. 

The adapted image and text representations are defined as:
\begin{equation}
\tilde{\mathbf{v}}_i
=
\mathbf{v}_i
+
W_{\mathrm{up}}
\sigma\left(W_{\mathrm{down}}\mathbf{v}_i\right),
\end{equation}
and
\begin{equation}
\tilde{\mathbf{u}}_i
=
\mathbf{u}_i
+
W_{\mathrm{up}}
\sigma\left(W_{\mathrm{down}}\mathbf{u}_i\right),
\end{equation}
where $W_{\mathrm{up}}\in\mathbb{R}^{d\times r}$ and
$W_{\mathrm{down}}\in\mathbb{R}^{r\times d}$ denote the shared down-projection and up-projection matrices, respectively, and $\sigma(\cdot)$ is the GELU activation function.

The residual structure provides a near-identity mapping at initialization, helping retain the original semantic structure while allowing the embedding space to be gradually adapted to channel distortions. Because the pretrained encoders remain frozen, the adapter introduces only a small number of trainable parameters.

\subsection{SNR-Aware Injection}
To enhance robustness under varying noise levels, we adopt a batch-level SNR injection strategy during training. Instead of optimizing the model under a fixed channel setting, the SNR for each batch, denoted by $\gamma_b$, is randomly sampled from a predefined range:
\begin{equation}
    \gamma_b \sim \mathcal{U}(\gamma_{\min}, \gamma_{\max})
\end{equation}
where $\gamma_{\min}$ and $\gamma_{\max}$ denote the lower and upper bounds, respectively. The sampled SNR is converted to linear scale as
\(
\gamma_b = 10^{\gamma_b^{\mathrm{dB}}/10},
\)
and shared by all samples within the corresponding mini-batch. Given the adapted features $\tilde{\mathbf{v}}_i$ and $\tilde{\mathbf{u}}_i$, the noise-aware features are modeled as:
\begin{equation}
    \hat{\mathbf{v}}_i = \tilde{\mathbf{v}}_i + \mathbf{n}_i^{(v)}, 
    \qquad
    \hat{\mathbf{u}}_i = \tilde{\mathbf{u}}_i + \mathbf{n}_i^{(u)}
\end{equation}
where $\mathbf{n}_i^{(v)} \sim \mathcal{N}(0, (\sigma_i^{(v)})^2 \mathbf{I}), \mathbf{n}_i^{(u)} \sim \mathcal{N}(0, (\sigma_i^{(u)})^2 \mathbf{I})$ are independent Gaussian noise terms.
To maintain a consistent SNR definition across samples with varying feature magnitudes, the noise variance is scaled according to the feature power:
\begin{equation}
    (\sigma_i^{(v)})^2 =
    \frac{\|\tilde{\mathbf{v}}_i\|^2 / d}{\gamma_b},
    \qquad
    (\sigma_i^{(u)})^2 =
    \frac{\|\tilde{\mathbf{u}}_i\|^2 / d}{\gamma_b}
\end{equation}
where $d$ denotes the feature dimension. This formulation ensures that the effective SNR is controlled by $\gamma_b$ while adapting to the scale of individual feature representations.

By exposing the model across a wide range of SNR conditions within the AWGN channel, the adapter learns noise-aware representations that remain robust and adaptive across varying channel qualities, thereby improving generalization without requiring SNR-specific tuning.

\subsection{Cross-Modal Contrastive Learning}
To preserve semantic alignment under channel distortions, we adopt a symmetric contrastive objective. 
We denote the clean features as $(\mathbf{v}_i, \mathbf{u}_i)$ extracted from pretrained encoders and the corresponding noise-aware features as $(\hat{\mathbf{v}}_i, \hat{\mathbf{u}}_i)$ obtained after SNR-aware injection. In the I2T setting, the noise-aware image feature and its corresponding clean cross-modal text feature form a positive pair, while all other pairs act as negatives.
The I2T contrastive loss is defined as:
\begin{equation}\label{eq:I2T}
\mathcal{L}_{\text{I2T}}(i) =
- \log 
\frac{\exp(\text{sim}(\hat{\mathbf{v}}_i, \mathbf{u}_i) / \tau)}
{\sum_{k=1}^{N} \exp(\text{sim}(\hat{\mathbf{v}}_i, \mathbf{u}_k) / \tau)}
\end{equation}
where $\text{sim}(\cdot,\cdot)$ denotes cosine similarity; and $\tau$ is a temperature parameter. Similarly, the T2I contrastive loss, aligning the noise-aware text feature $\hat{\mathbf{u}}_i$ with the clean image feature $\mathbf{v}_i$, is given by:
\begin{equation}\label{eq:T2I}
\mathcal{L}_{\text{T2I}}(i) =
- \log 
\frac{\exp(\text{sim}(\hat{\mathbf{u}}_i, \mathbf{v}_i) / \tau)}
{\sum_{k=1}^{N} \exp(\text{sim}(\hat{\mathbf{u}}_i, \mathbf{v}_k) / \tau)}
\end{equation}

This bidirectional objective encourages the noise-aware features to remain aligned with their clean cross-modal counterparts, while using other samples as negatives to preserve discriminative semantic relationships rather than merely reducing feature-level distortion. The overall contrastive loss is obtained by averaging over the mini-batch:
\begin{equation}\label{eq:con}
\mathcal{L}_{\text{con}} =
\frac{1}{N} \sum_{i=1}^{N}
\left(
\mathcal{L}_{\text{I2T}}(i)
+
\mathcal{L}_{\text{T2I}}(i)
\right)
\end{equation}

\subsection{Similarity Distribution Distillation}
To preserve the semantic similarity structure under channel distortion, we introduce an I2T similarity distribution distillation objective that aligns the similarity distributions induced by clean and noise-aware features. Specifically, for each clean image feature $\mathbf{v}i$, we compute its similarity distribution over all clean text features as:
\begin{equation}\label{eq:pclean}
\mathbf{p}_{i,j}^{\text{clean}} = 
\frac{\exp(\text{sim}(\mathbf{v}_i, \mathbf{u}_j)/T)}{\sum_{k=1}^{N} \exp(\text{sim}(\mathbf{v}_i, \mathbf{u}_k)/T)},
\end{equation}
where $\mathbf{p}_i^{\text{clean}}=[\mathbf{p}_{i,j}^{\text{clean}}]_{j=1}^N \in \mathbb{R}^{N}$ denotes the normalized similarity distribution over texts in terms of $\mathbf{v}_i$ and $T$ is a temperature parameter.

Similarly, we compute the corresponding similarity distribution using the noise-aware image feature $\hat{\mathbf{v}}i$ with respect to the same set of clean text features:
\begin{equation}\label{eq:precv}
\mathbf{p}_{i,j}^{\text{recv}} = 
\frac{\exp(\text{sim}(\hat{\mathbf{v}}_i, \mathbf{u}_j)/T)}
{\sum_{k=1}^{N} \exp(\text{sim}(\hat{\mathbf{v}}_i, \mathbf{u}_k)/T)}.
\end{equation}
where $\mathbf{p}_i^{\text{recv}}=[\mathbf{p}_{i,j}^{\text{recv}}]_{j=1}^N \in \mathbb{R}^{N}$ denotes the normalized similarity distribution over texts in terms of $\hat{\mathbf{v}}_i$.
To align the noise-aware representation with its clean counterpart, we minimize the Kullback–Leibler (KL) divergence between the two distributions:
\begin{equation}\label{eq:rc}
\mathcal{L}_{\text{sdd}} =
\frac{1}{N} \sum_{i=1}^{N} \text{KL} \left( \mathbf{p}_i^{\text{clean}} \parallel \mathbf{p}_i^{\text{recv}} \right)
\end{equation}
Although the same objective can be formulated symmetrically for T2I retrieval by exchanging the query and candidate modalities, we apply it primarily in the I2T direction to reduce training overhead. This design is motivated by our observation that image representations are more sensitive to channel-induced perturbations in the considered setting; therefore, using distorted image features as queries directly targets the more vulnerable retrieval direction while avoiding the additional computation required by a bidirectional objective.

\subsection{Overall Objective Function}
The overall training objective combines contractive semantic alignment (Eq. (\ref{eq:con})) and similarity distribution consistency (Eq. (\ref{eq:rc})) under channel distortion:
\begin{equation}
\mathcal{L} =
\lambda \mathcal{L}_{\text{con}} +
\beta \mathcal{L}_{\text{sdd}}
\end{equation}
where $\lambda$ and $\beta$ are hyperparameters that balance the two components. 
The model is trained end-to-end, with only the adapter parameters $W_{\text{down}}$ and $W_{\text{up}}$ being updated, while the pretrained encoders remain fixed. All objectives are computed over mini-batches, including the negative pairs in Eqs. (\ref{eq:I2T}) and (\ref{eq:T2I}), and the similarity distributions in Eqs.~(\ref{eq:pclean}) and (\ref{eq:precv}).
The contrastive loss promotes cross-modal alignment between noise-aware and clean features, whereas the similarity distribution distillation loss preserves the global similarity structure within each mini-batch. These objectives yield robust and discriminative representations for cross-modal retrieval under channel distortion.

\section{Experiments}

\subsection{Experimental Setup}
\subsubsection{Datasets and Metrics}


We evaluate our method on Flickr30K~\cite{young2014image}, which consists of 31,783 images, each paired with five descriptive captions, resulting in a total of 158,915 image–text pairs. This dataset provides a standard benchmark for cross-modal retrieval tasks, offering rich semantic diversity and fine-grained alignment between visual and textual modalities. During training, one caption is randomly sampled from the five available captions for each image, while a fixed caption is used during evaluation following the standard protocol. The performance is evaluated using Recall at Rank $k$ ($R@k$, $k=1,5$) for both the I2T and T2I retrieval tasks.

\subsubsection{Baselines}
To evaluate the effectiveness of our proposed SemCom framework, we compare it with three standard CLIP backbones \cite{radford2021learning} as direct transmission baselines:

\begin{itemize}
\item \textbf{CLIP-ViT-B/16}: A transformer variant with a smaller patch size of $16 \times 16$, enabling finer-grained spatial modeling and typically stronger semantic alignment.

\item \textbf{CLIP-ViT-B/32}: A transformer-based baseline with a patch size of $32 \times 32$, offering a standard trade-off between performance and computational cost.

\item \textbf{CLIP-RN101}: A CNN-based baseline using the ResNet-101 architecture, representing strong convolutional feature extraction for cross-modal tasks.
\end{itemize}

For a fair comparison, all features are extracted from the frozen CLIP encoders and power-normalized before transmission through the simulated wireless channels under identical SNR conditions.

\begin{table*}[ht!]
\centering
\footnotesize
\renewcommand{\arraystretch}{1.3} 
\setlength{\tabcolsep}{4.5pt}

\begin{tabular}{|c|c|cc|cc|cc|cc|cc|cc|cc|}
\hline
\multirow{2}{*}{\textbf{Method}} & \multirow{2}{*}{\textbf{Channel}}
& \multicolumn{2}{c|}{SNR = $-10$} 
& \multicolumn{2}{c|}{SNR = $-5$} 
& \multicolumn{2}{c|}{SNR = $0$}
& \multicolumn{2}{c|}{SNR = $5$}
& \multicolumn{2}{c|}{SNR = $10$}
& \multicolumn{2}{c|}{SNR = $15$}
& \multicolumn{2}{c|}{SNR = $20$} \\
\cline{3-16}
& & R@1 & R@5 & R@1 & R@5 & R@1 & R@5 & R@1 & R@5 & R@1 & R@5 & R@1 & R@5 & R@1 & R@5 \\
\hline \hline

ViT-B/16 & \multirow{2}{*}{AWGN} & 5.1 & 12.0 & 19.6 & 39.8 & 42.6 & 71.2 & 59.8 & 85.4 & 70.2 & 91.1 & 71.6 & 92.6 & 72.6 & 93.0 \\
RoSC     &                       & \textbf{20.8} & \textbf{46.7} & \textbf{53.9} & \textbf{80.8} & \textbf{67.6} & \textbf{92.0} & \textbf{74.4} & \textbf{94.4} & \textbf{77.0} & \textbf{94.4} & \textbf{77.2} & \textbf{94.8} & \textbf{76.6} & \textbf{94.8} \\ 
\hline 

ViT-B/16 & \multirow{2}{*}{RAYLEIGH} & 3.9 & 10.2 & 11.4 & 27.4 & 33.4 & 58.5 & 50.0 & 77.1 & 58.5 & 83.7 & 60.4 & 86.5 & 61.0 & 86.0 \\
RoSC     &                           & \textbf{17.5} & \textbf{38.9} & \textbf{45.1} & \textbf{73.8} & \textbf{64.7} & \textbf{89.5} & \textbf{71.7} & \textbf{92.2} & \textbf{73.8} & \textbf{92.8} & \textbf{74.4} & \textbf{94.0} & \textbf{74.3} & \textbf{94.6} \\ 
\hline

ViT-B/32 & \multirow{2}{*}{AWGN} & 3.7 & 10.7 & 17.1 & 37.6 & 39.7 & 66.5 & 61.8 & 82.6 & 67.4 & 89.1 & 68.5 & 89.8 & 69.5 & 90.4 \\
RoSC     &                       & \textbf{19.4} & \textbf{43.5} & \textbf{46.1} & \textbf{76.4} & \textbf{61.4} & \textbf{88.3} & \textbf{66.9} & \textbf{91.1} & \textbf{68.7} & \textbf{91.3} & \textbf{70.5} & \textbf{91.9} & \textbf{70.6} & \textbf{91.7} \\ 
\hline 

ViT-B/32 & \multirow{2}{*}{RAYLEIGH} & 3.3 & 7.9 & 11.3 & 26.2 & 31.3 & 56.6 & 49.8 & 76.0 & 58.9 & 82.4 & 58.5 & 82.9 & 59.8 & 84.5 \\
RoSC     &                           & \textbf{13.1} & \textbf{34.2} & \textbf{39.8} & \textbf{71.4} & \textbf{57.5} & \textbf{84.8} & \textbf{63.6} & \textbf{88.9} & \textbf{65.3} & \textbf{90.2} & \textbf{67.5} & \textbf{90.3} & \textbf{67.0} & \textbf{91.3} \\ 
\hline

RN101 & \multirow{2}{*}{AWGN} & 2.1 & 9.7 & 10.6 & 26.6 & 35.3 & 61.9 & 55.6 & 81.1 & 62.2 & 86.8 & 65.7 & 88.9 & 67.1 & 89.2 \\
RoSC  &                       & \textbf{13.9} & \textbf{33.2} & \textbf{39.2} & \textbf{69.2} & \textbf{58.6} & \textbf{85.7} & \textbf{66.5} & \textbf{90.6} & \textbf{68.1} & \textbf{91.2} & \textbf{70.8} & \textbf{92.1} & \textbf{70.1} & \textbf{91.5} \\ 
\hline 

RN101 & \multirow{2}{*}{RAYLEIGH} & 2.0 & 6.5 & 6.5 & 19.8 & 25.8 & 50.9 & 43.7 & 68.4 & 50.4 & 77.3 & 54.6 & 79.0 & 55.4 & 79.5 \\
RoSC  &                           & \textbf{11.3} & \textbf{28.7} & \textbf{32.2} & \textbf{59.8} & \textbf{52.7} & \textbf{81.3} & \textbf{63.3} & \textbf{88.3} & \textbf{63.7} & \textbf{89.5} & \textbf{67.2} & \textbf{89.4} & \textbf{66.8} & \textbf{91.1} \\ 
\hline

\end{tabular}
\caption{I2T performance comparison under AWGN and Rayleigh channels across different SNR conditions.}
\label{tab:snr_results_I2T}
\end{table*}

\begin{table*}[ht!]
\centering
\footnotesize
\renewcommand{\arraystretch}{1.3} 
\setlength{\tabcolsep}{4.5pt}

\begin{tabular}{|c|c|cc|cc|cc|cc|cc|cc|cc|}
\hline
\multirow{2}{*}{\textbf{Method}} & \multirow{2}{*}{\textbf{Channel}}
& \multicolumn{2}{c|}{SNR = $-10$} 
& \multicolumn{2}{c|}{SNR = $-5$} 
& \multicolumn{2}{c|}{SNR = $0$}
& \multicolumn{2}{c|}{SNR = $5$}
& \multicolumn{2}{c|}{SNR = $10$}
& \multicolumn{2}{c|}{SNR = $15$}
& \multicolumn{2}{c|}{SNR = $20$} \\
\cline{3-16}
& & R@1 & R@5 & R@1 & R@5 & R@1 & R@5 & R@1 & R@5 & R@1 & R@5 & R@1 & R@5 & R@1 & R@5 \\
\hline \hline

ViT-B/16 & \multirow{2}{*}{AWGN} & 3.8 & 13.8 & 20.9 & 44.9 & 45.8 & 73.6 & 61.2 & 85.4 & 66.5 & 88.0 & 70.0 & 91.4 & 70.2 & 91.0 \\
RoSC     &                       & \textbf{17.0} & \textbf{43.6} & \textbf{46.9} & \textbf{77.6} & \textbf{65.3} & \textbf{88.9} & \textbf{70.7} & \textbf{91.8} & \textbf{71.6} & \textbf{92.8} & \textbf{72.7} & \textbf{93.2} & \textbf{72.6} & \textbf{93.0} \\ 
\hline 

ViT-B/16 & \multirow{2}{*}{RAYLEIGH} & 3.4 & 12.7 & 15.3 & 33.9 & 36.8 & 63.9 & 53.4 & 80.2 & 60.8 & 83.3 & 62.2 & 86.9 & 63.8 & 86.3 \\
RoSC     &                           & \textbf{13.1} & \textbf{34.0} & \textbf{38.7} & \textbf{69.9} & \textbf{59.9} & \textbf{86.6} & \textbf{67.2} & \textbf{90.4} & \textbf{70.0} & \textbf{91.6} & \textbf{70.1} & \textbf{92.2} & \textbf{70.4} & \textbf{91.7} \\ 
\hline

ViT-B/32 & \multirow{2}{*}{AWGN} & 3.6 & 13.0 & 16.4 & 38.9 & 43.4 & 70.6 & 58.0 & 84.4 & 64.4 & 87.2 & 67.0 & 88.8 & 66.5 & 89.1 \\
RoSC     &                       & \textbf{14.5} & \textbf{37.5} & \textbf{41.1} & \textbf{72.5} & \textbf{59.1} & \textbf{86.8} & \textbf{66.4} & \textbf{90.1} & \textbf{69.2} & \textbf{91.2} & \textbf{69.9} & \textbf{91.7} & \textbf{70.8} & \textbf{91.5} \\ 
\hline 

ViT-B/32 & \multirow{2}{*}{RAYLEIGH} & 3.3 & 10.2 & 13.5 & 31.6 & 33.1 & 59.0 & 50.2 & 76.9 & 56.9 & 81.0 & 57.8 & 85.0 & 58.9 & 84.8 \\
RoSC     &                           & \textbf{12.7} & \textbf{32.3} & \textbf{33.5} & \textbf{65.4} & \textbf{51.3} & \textbf{82.9} & \textbf{62.5} & \textbf{87.6} & \textbf{64.1} & \textbf{90.2} & \textbf{65.7} & \textbf{90.8} & \textbf{65.8} & \textbf{90.0} \\ 
\hline

RN101 & \multirow{2}{*}{AWGN} & 5.0 & 14.1 & 21.3 & 41.3 & 43.4 & 70.4 & 57.5 & 81.8 & 64.8 & 87.3 & 66.5 & 87.5 & 66.5 & 88.1 \\
RoSC  &                       & \textbf{16.9} & \textbf{40.7} & \textbf{43.0} & \textbf{73.3} & \textbf{62.5} & \textbf{87.0} & \textbf{67.3} & \textbf{90.7} & \textbf{70.3} & \textbf{91.6} & \textbf{70.4} & \textbf{91.3} & \textbf{70.7} & \textbf{91.7} \\ 
\hline 

RN101 & \multirow{2}{*}{RAYLEIGH} & 4.0 & 10.2 & 14.5 & 30.4 & 31.7 & 58.3 & 46.2 & 72.6 & 53.5 & 77.5 & 54.6 & 81.5 & 54.9 & 79.6 \\
RoSC  &                           & \textbf{12.2} & \textbf{30.0} & \textbf{39.7} & \textbf{66.6} & \textbf{56.0} & \textbf{82.1} & \textbf{63.2} & \textbf{87.1} & \textbf{64.4} & \textbf{88.4} & \textbf{66.1} & \textbf{91.0} & \textbf{66.4} & \textbf{89.8} \\ 
\hline

\end{tabular}
\caption{T2I performance comparison under AWGN and Rayleigh channels across different SNR conditions.}
\label{tab:snr_results_T2I}
\end{table*}

\subsection{Implementation Details}
The proposed SemCom framework is implemented in PyTorch. We leverage a frozen CLIP \cite{radford2021learning} encoder as the semantic backbone to extract 512-dimensional representations. To enhance robustness against channel distortion, we introduce a lightweight residual Feature Adapter at the transmitter side. Specifically, the adapter follows a bottleneck design with a reduction ratio of 4, projecting features from 512 to 128 dimensions, followed by a GELU activation for efficient semantic adaptation. The entire system is trained end-to-end using a multi-task objective, with loss weights set to $\lambda = 0.50$ and $\beta = 1.00$. To improve generalization under varying channel conditions, the signal-to-noise ratio (SNR) during training is uniformly sampled from $[0, 20]$~dB.

All experiments are conducted on a high-performance computing node equipped with an NVIDIA H100 GPU with 80GB of GPU memory. The model is trained for 20 epochs using the AdamW optimizer with an initial learning rate of $1 \times 10^{-3}$ and a batch size of 128. A cosine annealing schedule is employed for learning rate decay, and the weight decay is set to $1 \times 10^{-4}$ to ensure stable convergence.

\vspace{-0.2cm}
\subsection{Performance under Different SNR Conditions}
Tables \ref{tab:snr_results_I2T} and \ref{tab:snr_results_T2I} present a comprehensive comparison between the proposed RoSC framework and various CLIP-based baselines across a wide range of SNR levels under both AWGN and Rayleigh channels. Overall, RoSC consistently outperforms all baseline methods in both I2T and T2I retrieval tasks, demonstrating superior robustness against channel impairments. The performance gains are particularly pronounced in low-SNR regimes, where standard features typically collapse due to severe noise. For instance, under an AWGN channel at SNR = $-10$ dB, RoSC significantly elevates the I2T $R@1$ metrics: from $5.1\%$ to $20.8\%$ for ViT-B/16, from $3.7\%$ to $19.4\%$ for ViT-B/32, and from $2.1\%$ to $13.9\%$ for RN101. A similar trend is observed under Rayleigh fading, confirming that RoSC effectively mitigates the deleterious effects of multi-path fading. As the channel quality improves, RoSC maintains a substantial performance margin over the baselines. At a moderate SNR of $10$ dB under Rayleigh fading, RoSC improves the T2I $R@5$ from $83.3\%$ to $91.6\%$ for ViT-B/16, from $81.0\%$ to $90.2\%$ for ViT-B/32 and from $77.5\%$ to $88.4\%$ for RN101. These consistent improvements across diverse backbones and SNR levels underscore the strong generalization capability and reliability of the proposed residual Feature Adapter in dynamic wireless environments.

\vspace{-0.2cm}
\subsection{Ablation Studies}
\begin{figure}[t]
\centering
\includegraphics[width=0.7\linewidth]{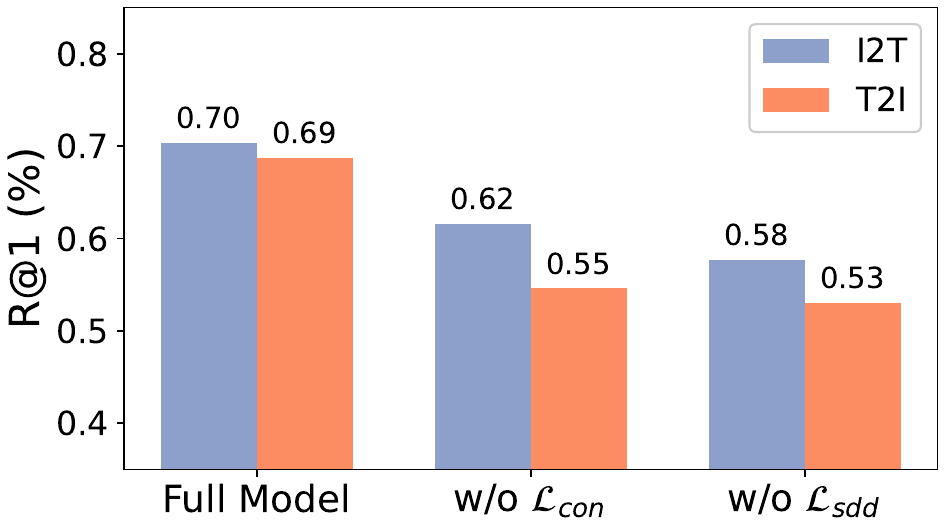}
\caption{Ablation study on the impact of loss components in an AWGN channel with SNR = 10 dB.}
\label{fig:ablation}
\vspace{-0.5cm}
\end{figure}

To evaluate the key components of our proposed framework, we conduct ablation experiments over an AWGN channel with SNR = 10 dB, with the results illustrated in Fig.~\ref{fig:ablation}. The removal of the cross-modal contrastive loss ($\mathcal{L}_{\text{con}}$) leads to a performance degradation of approximately 8\% for the I2T task and 14\% for the T2I task, underscoring its essential role in feature alignment. The similarity distribution distillation loss ($\mathcal{L}_{\text{sdd}}$) also brings clear improvements, with gains of 12\% for I2T and 16\% for T2I. Overall, these results demonstrate that both losses play complementary roles, where $\mathcal{L}_{\text{con}}$ ensures robust cross-modal alignment and $\mathcal{L}_{\text{sdd}}$ further preserves the relative similarity structure, leading to improved retrieval performance.

\subsection{Parameter Sensitivity Analysis}
\begin{figure}[t]
\centering
\includegraphics[width=0.49\linewidth, trim=1.3cm 0.62cm 1.3cm 0.62cm, clip]{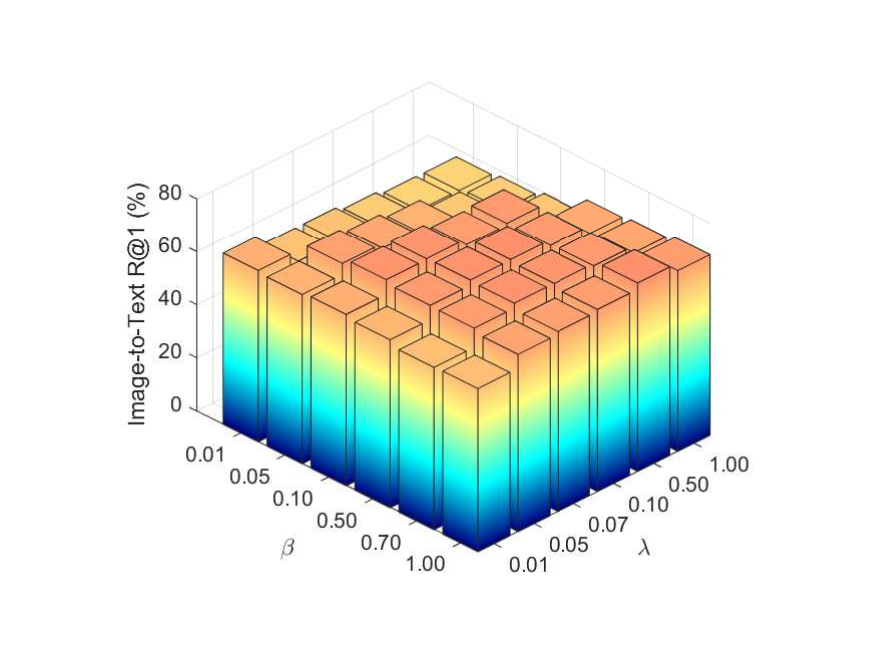}%
\hfill
\includegraphics[width=0.49\linewidth, trim=1.3cm 0.62cm 1.3cm 0.62cm, clip]{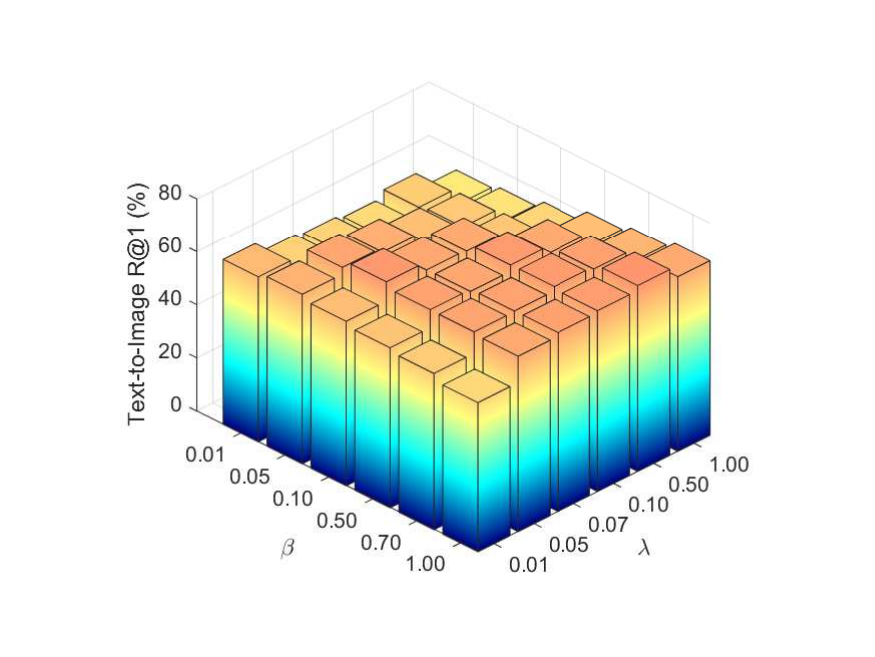}
\\[-0.2cm]
\caption{Hyperparameter sensitivity analysis for I2T and T2I retrieval under an AWGN channel with SNR = 10 dB.}
\label{fig:param_sensitivity}
\vspace{-0.4cm}
\end{figure}

In RoSC, two hyperparameters, $\lambda$ and $\beta$, are introduced to balance multiple objectives in the loss function. To assess the model’s sensitivity to these parameters, we conducted experiments for both I2T and T2I tasks with SNR of 10 dB. As shown in Figure~\ref{fig:param_sensitivity}, the performance remains consistently strong as $\lambda$ varies in the range of $[0.05, 0.50]$ and $\beta$ in $[0.10, 1.00]$. The results indicate that the overall performance is relatively stable, exhibiting no substantial fluctuations across the tested configurations. Consequently, we choose $\lambda = 0.50$ and $\beta = 1.00$ as the default settings for all experiments.


\section{Conclusion}
In this work, we propose RoSC, a robust SemCom framework for cross-modal retrieval under noisy channel conditions. RoSC uses a lightweight shared residual adapter to refine semantic features before transmission, enhancing robustness while maintaining cross-modal alignment. A batch-level SNR injection strategy enables learning across diverse noise conditions. Combined with contrastive alignment and similarity distribution distillation, the model preserves cross-modal similarity structure and improves retrieval reliability. Experiments show that RoSC consistently outperforms baseline methods across different SNRs and channel types.

\vspace{-0.2cm}
\section{Acknowledgement}
This work was supported in part by the National Science Foundation under Grants CNS-2153358, CNS-2245918, and OAC-2413654; the National Security Agency under Grant H98230-24-1-0095; DoW CoE-AIML under Grant W911NF-20-2-0277; DoW Griffiss Institute under Grant SA10012022030485; and the Commonwealth Cyber Initiative (CCI) and COVA CCI.

\bibliographystyle{IEEEtran}

\bibliography{file}

@inproceedings{zhao2024heterogeneous,
  title={Heterogeneous federated semantic communication for time series forecasting},
  author={Zhao, Bowen and Xing, Huanlai and Xu, Lexi and Zheng, Danyang and Peng, Jincheng and Xiao, Zhiwen and Feng, Li},
  booktitle={GLOBECOM 2024-2024 IEEE Global Communications Conference},
  pages={2059--2064},
  year={2024},
  organization={IEEE}
}

@article{peng2025security,
  title={Security enhanced computation offloading for collaborative inference at semantic-communication-empowered edge},
  author={Peng, Jincheng and Xing, Huanlai and Chen, Xiangyi and Li, Yang and Cui, Yunhe and Zheng, Danyang and Ale, Laha and Feng, Li},
  journal={IEEE Transactions on Mobile Computing},
  volume={24},
  number={9},
  pages={8071--8088},
  year={2025},
  publisher={IEEE}
}

@inproceedings{wijesinghe2025taco,
  title={TACO: Rethinking Semantic Communications with Task Adaptation and Context Embedding},
  author={Wijesinghe, Achintha and Wang, Weiwei and Wanninayaka, Suchinthaka and Zhang, Songyang and Ding, Zhi},
  booktitle={GLOBECOM 2025-2025 IEEE Global Communications Conference},
  pages={4024--4029},
  year={2025},
  organization={IEEE}
}

@article{liu2025multi,
  title={Multi-modal integrated sensing and communication in internet of things with large language models},
  author={Liu, Ao and Jiang, Weiwei and Huang, Sai and Feng, Zhiyong},
  journal={IEEE Internet of Things Magazine},
  volume={8},
  number={5},
  pages={103--111},
  year={2025},
  publisher={IEEE}
}

@inproceedings{wang2025ecsc,
  title={ECSC: Energy-calibrated semantic communication},
  author={Wang, Ziyu and Du, Yiming and Ning, Rui and Takabi, Daniel and Li, Lusi},
  booktitle={MILCOM 2025},
  pages={1359--1364},
  year={2025},
  organization={IEEE}
}

@inproceedings{wang2025contrastive,
  title={Contrastive multi-hop semantic communication},
  author={Wang, Yao and Hu, Chunyu and Li, Jian and Ning, Rui and Li, Lusi and Takabi, Daniel},
  booktitle={MILCOM 2025-2025 IEEE Military Communications Conference (MILCOM)},
  pages={1353--1358},
  year={2025},
  organization={IEEE}
}

@article{wang2025cross,
  title={Cross-modal retrieval: a systematic review of methods and future directions},
  author={Wang, Tianshi and Li, Fengling and Zhu, Lei and Li, Jingjing and Zhang, Zheng and Shen, Heng Tao},
  journal={Proceedings of the IEEE},
  volume={112},
  number={11},
  pages={1716--1754},
  year={2025},
  publisher={IEEE}
}

@article{bourtsoulatze2019deep,
  title={Deep joint source-channel coding for wireless image transmission},
  author={Bourtsoulatze, Eirina and Kurka, David Burth and G{\"u}nd{\"u}z, Deniz},
  journal={IEEE Transactions on Cognitive Communications and Networking},
  volume={5},
  number={3},
  pages={567--579},
  year={2019},
  publisher={IEEE}
}

@inproceedings{radford2021learning,
  title={Learning transferable visual models from natural language supervision},
  author={Radford, Alec and Kim, Jong Wook and Hallacy, Chris and Ramesh, Aditya and Goh, Gabriel and Agarwal, Sandhini and Sastry, Girish and Askell, Amanda and Mishkin, Pamela and Clark, Jack and others},
  booktitle={International conference on machine learning},
  pages={8748--8763},
  year={2021},
  organization={PmLR}
}

@article{xie2022task,
  title={Task-oriented multi-user semantic communications},
  author={Xie, Huiqiang and Qin, Zhijin and Tao, Xiaoming and Letaief, Khaled B},
  journal={IEEE Journal on Selected Areas in Communications},
  volume={40},
  number={9},
  pages={2584--2597},
  year={2022},
  publisher={IEEE}
}

@article{young2014image,
  title={From image descriptions to visual denotations: New similarity metrics for semantic inference over event descriptions},
  author={Young, Peter and Lai, Alice and Hodosh, Micah and Hockenmaier, Julia},
  journal={Transactions of the association for computational linguistics},
  volume={2},
  pages={67--78},
  year={2014}
}

@article{li2024ckdh,
  title={CKDH: CLIP-based knowledge distillation hashing for cross-modal retrieval},
  author={Li, Jiaxing and Wong, Wai Keung and Jiang, Lin and Fang, Xiaozhao and Xie, Shengli and Xu, Yong},
  journal={IEEE Transactions on Circuits and Systems for Video Technology},
  volume={34},
  number={7},
  pages={6530--6541},
  year={2024},
  publisher={IEEE}
}

@inproceedings{ding2021snr,
  title={SNR-adaptive deep joint source-channel coding for wireless image transmission},
  author={Ding, Mingze and Li, Jiahui and Ma, Mengyao and Fan, Xiaopeng},
  booktitle={ICASSP 2021-2021 IEEE International Conference on Acoustics, Speech and Signal Processing (ICASSP)},
  pages={1555--1559},
  year={2021},
  organization={IEEE}
}

@article{xie2021deep,
  title={Deep learning enabled semantic communication systems},
  author={Xie, Huiqiang and Qin, Zhijin and Li, Geoffrey Ye and Juang, Biing-Hwang},
  journal={IEEE transactions on signal processing},
  volume={69},
  pages={2663--2675},
  year={2021},
  publisher={IEEE}
}

@article{weng2021semantic,
  title={Semantic communication systems for speech transmission},
  author={Weng, Zhenzi and Qin, Zhijin},
  journal={IEEE Journal on Selected Areas in Communications},
  volume={39},
  number={8},
  pages={2434--2444},
  year={2021},
  publisher={IEEE}
}

@article{jiang2025visual,
  title={Visual language model based cross-modal semantic communication systems},
  author={Jiang, Feibo and Tang, Chuanguo and Dong, Li and Wang, Kezhi and Yang, Kun and Pan, Cunhua},
  journal={IEEE Transactions on Wireless Communications},
  year={2025},
  publisher={IEEE}
}

@article{xu2021wireless,
  title={Wireless image transmission using deep source channel coding with attention modules},
  author={Xu, Jialong and Ai, Bo and Chen, Wei and Yang, Ang and Sun, Peng and Rodrigues, Miguel},
  journal={IEEE Transactions on Circuits and Systems for Video Technology},
  volume={32},
  number={4},
  pages={2315--2328},
  year={2021},
  publisher={IEEE}
}

@article{xie2022vqa,
  author={Xie, Huiqiang and Qin, Zhijin and Li, Geoffrey Ye},
  title={Task-Oriented Multi-User Semantic Communications for {VQA}},
  journal={IEEE Wireless Communications Letters},
  volume={11},
  number={3},
  pages={553--557},
  year={2022},
  doi={10.1109/LWC.2021.3136045}
}

@article{liang2025image,
  author={Liang, Chengyang and Li, Dong},
  title={Image Generation With Supervised Selection Based on Multimodal Features for Semantic Communications},
  journal={IEEE Transactions on Communications},
  year={2025},
  doi={10.1109/TCOMM.2025.3615798}
}

\end{document}